\documentclass[letterpaper,10pt,journal]{IEEEtran}
\usepackage{amsmath,amsfonts,amssymb}
\usepackage[T1]{fontenc}
\usepackage{array}
\usepackage{textcomp}
\usepackage{url}
\usepackage{graphicx}
\usepackage{cite}
\newtheorem{proposition}{Proposition}
\newtheorem{remark}{Remark}
\newtheorem{corollary}{Corollary}

\begin{document}

\title{Level Crossing Rate Approximations for Composite FSO Channels With Uniform Error Guarantees}

\author{Dong-ha~Oh,~\IEEEmembership{Student Member, IEEE,} Yu-jin~Choi,~\IEEEmembership{Student Member, IEEE,} Ji-sang~Yoo,~\IEEEmembership{Student Member, IEEE,} and Jung-Hoon~Noh,~\IEEEmembership{Member, IEEE}%
\thanks{This work was supported by the National Research Foundation of Korea under Grant RS-2026-25497.}%
\thanks{The authors are with the College of Electrical and Computer Engineering, Chungbuk National University, Cheongju, Republic of Korea (e-mail: odh9452@naver.com; eugene158@naver.com; wltkd0324@naver.com; jh.noh@chungbuk.ac.kr). (\textit{Corresponding author: Jung-Hoon Noh.})}%
}

\markboth{PREPRINT}%
{Level Crossing Rate Approximations for Composite FSO Channels With Uniform Error Guarantees}

\maketitle

\begin{abstract}
The level crossing rate (LCR) describes how often fades occur in wireless links. For composite free-space optical (FSO) channels with independent lognormal turbulence and Rician pointing displacement, exact LCR evaluation with both gains varying in time requires numerical integration. We analyze the root-sum-of-squares (RSS) approximation, a lower bound combining two quasi-static limiting LCRs. Each limiting LCR neglects one source of temporal variation while retaining both marginal gain distributions. From these rates, we derive a sharp weighted-sum upper bound that, together with the RSS lower bound, guarantees relative RSS underestimation uniformly below 3.21\% across the stated model family. The geometric mean of the bounds gives a corrected estimate with a uniform two-sided relative-error bound below 1.65\%. The limiting-rate ratio at the reception threshold also gives a sufficient condition for using the larger limiting LCR alone within a prescribed tolerance. At zero boresight, closed-form limiting LCRs enable quadrature-free evaluation of RSS, the weighted-sum upper bound, the corrected estimate, and the dominant-rate condition. Gaussian-process simulations assess the analytical LCRs. Separate comparisons with converged numerical integration across 1200 sampled conditions give maximum observed absolute relative errors of approximately 3.05\% for RSS and 1.63\% for the corrected estimate.
\end{abstract}


\section{Introduction}
\IEEEPARstart{F}{ree-space} optical (FSO) links provide high-capacity wireless connectivity for terrestrial backhaul, satellite downlinks, and airborne platforms~\cite{khalighi2014,kaushal2017,hamza2019}. Atmospheric turbulence causes irradiance fluctuations, while mechanical vibration, platform motion, and tracking errors change the fraction of power collected by the receiver~\cite{andrews2005,farid2007,kaymak2018}. The composite gain distribution determines the fraction of time the link spends below a reception threshold. The level crossing rate (LCR) describes how often these outages begin and depends on how rapidly the turbulence and pointing gains vary. Together with the outage probability, the LCR determines the mean fade duration.

Existing FSO studies have derived integral expressions for the LCR and average outage duration under lognormal turbulence and Rician displacement, together with bounds for multihop transmission~\cite{issaid2019}. These expressions enable numerical evaluation for specified channel conditions. Related analyses consider satellite-to-UAV links~\cite{le2021}, multi-aperture high-speed-train architectures~\cite{girdher2024}, and multihop turbulence channels~\cite{stefanovic2021}. Crossing rates also provide transition information for finite-state FSO channel models~\cite{luo2024}.

In radio-frequency fading channels, LCR-based estimates of the mean time spent in each fading region have been used to assess how often adaptive transmission changes its constellation and power~\cite{goldsmith1997}. For Rayleigh fading, level-crossing asymptotics have supported packet-error and throughput analysis for Reed--Solomon-coded hybrid automatic repeat request (ARQ), including the selection of interleaving depth~\cite{lai2000}. For composite FSO channels, such analyses require crossing rates across reception thresholds and channel conditions. An LCR approximation can help compare the contributions of turbulence variation and pointing motion. To use the approximation reliably, one must establish when either source of temporal variation can be neglected, or how both contributions can be combined, within a prescribed error tolerance relative to the exact LCR.

The exact composite LCR accounts jointly for turbulence and pointing dynamics. A quasi-static approximation simplifies this dependence by neglecting one source of time variation when the two impairments evolve on different time scales. Slow building motion can motivate quasi-static pointing, which neglects pointing motion, whereas rapid platform jitter suggests quasi-static turbulence, which neglects turbulence variations~\cite{arnon2003,toplar2025,dennehy2018}. In either limit, averaging the conditional crossing rate over the slower gain retains both marginal gain distributions. The resulting limiting LCR is exact in its limit, but its accuracy for the fully dynamic channel depends on the contribution of the omitted dynamics to the crossing rate. This contribution varies with the reception threshold, both gain distributions, and the temporal rates, so the coherence times of the two processes alone do not determine when a single limiting LCR is sufficiently accurate. When the two limiting LCRs are comparable at the threshold, neglecting either source of time variation can cause substantial error.

The root-sum-of-squares (RSS) approximation combines the two limiting LCRs as the square root of the sum of their squares, accounting for both sources of time variation without requiring either gain to be quasi-static. For independent gains whose time derivatives are zero-mean Gaussian when conditioned on the respective gain values, general product-process inequalities show that RSS is a lower bound on the exact composite LCR, while the sum of the limiting rates is an upper bound~\cite{dester2025,dester2026}. For equal limiting rates, the interval between these bounds permits relative RSS underestimation up to approximately 29.29\%. Establishing whether RSS is accurate within a few percent therefore requires a tighter upper bound that accounts for the structure of the composite FSO channel.

We base our analysis on an exact representation of the composite LCR as an average of conditional crossing rates over the instantaneous beam displacement. This representation yields the two quasi-static limiting LCRs by neglecting either the turbulence or the pointing contribution to the time derivative of the logarithmic channel gain. Using this common representation, we derive a weighted-sum upper bound on the exact composite LCR that refines the sum upper bound in terms of the two limiting LCRs, with a weight determined by their ratio. Combined with the RSS lower bound, this upper bound guarantees relative RSS underestimation below 3.21\%. For independent lognormal turbulence and Rician pointing displacement under the temporal assumptions in Section~\ref{sec:model}, this uniform guarantee holds across positive thresholds, finite boresight offsets, and temporal rates whenever at least one gain varies with time, including conditions where the two limiting LCRs are comparable.

The two bounds also support refinement and selection of LCR approximations. The geometric mean of the RSS lower bound and the weighted-sum upper bound gives a corrected estimate with a smaller uniform two-sided relative-error bound. When one limiting LCR is much larger than the other, the weighted-sum upper bound provides a sufficient condition for using the larger limiting LCR alone within a chosen relative error tolerance. This condition compares the two limiting LCRs at the reception threshold rather than the coherence times alone.
At zero boresight, both limiting LCRs admit closed forms. These expressions allow RSS, the weighted-sum upper bound, the corrected estimate, and the dominant-rate condition to be evaluated without numerical integration.

We assess the analytical LCRs with Gaussian-process simulations. Approximation errors are evaluated separately against converged numerical integration of the exact composite LCR. Across 1200 parameter combinations, including nonzero boresight, the maximum observed RSS underestimation is approximately 3.05\%. On the same grid, the corrected estimate reduces the maximum observed absolute relative error to approximately 1.63\%, although its median error is larger than that of RSS.

The remainder of this paper is organized as follows. Section~\ref{sec:model} defines the model, and Section~\ref{sec:composite} formulates the exact composite LCR and derives its quasi-static limits. Section~\ref{sec:bounds} develops RSS bounds and limiting-rate criteria, Section~\ref{sec:results} presents numerical comparisons, and Section~\ref{sec:conclusion} concludes the paper. Longer proofs appear in the appendices.

\section{System Model}
\label{sec:model}

We consider an FSO link with dimensionless composite fading gain
\begin{equation}
H(t) = h_a(t)\, h_p(t),
\label{eq:composite}
\end{equation}
where $h_a(t)$ is the atmospheric turbulence gain and $h_p(t)$ is the pointing gain. Deterministic propagation attenuation is absorbed into the reference power, while aperture collection is retained in $h_p(t)$. We model atmospheric turbulence and mechanically induced beam displacement as independent processes, without explicitly modeling turbulence-induced beam wander or coupling through a tracking controller.

For weak turbulence, we model the irradiance as lognormal and write
\begin{equation}
h_a(t) = e^{Y(t)},
\label{eq:ha_def}
\end{equation}
where $Y(t)$ is a stationary Gaussian process with mean $\mu_Y$ and log-irradiance variance $\sigma_Y^2>0$. Here $\sigma_Y^2$ denotes $\operatorname{Var}(Y)$, whose relation to a propagation-based Rytov variance depends on the receiver and propagation model. Normalizing $\mathbb{E}[h_a]=1$ gives $\mu_Y = -\sigma_Y^2/2$, and independence of the two gains then gives $\mathbb{E}[H]=\mathbb{E}[h_p]$. The probability density function (PDF) of $h_a$ is
\begin{equation}
f_{h_a}(h) = \frac{1}{\sqrt{2\pi}\,\sigma_Y\, h}\exp\!\left[-\frac{(\ln h - \mu_Y)^2}{2\sigma_Y^2}\right],\quad h>0 .
\label{eq:ha_pdf}
\end{equation}

The PDF in \eqref{eq:ha_pdf} describes the turbulence gain at a given instant, whereas crossing rates also depend on how rapidly the log-irradiance varies in time. We assume that $Y(t)$ is mean-square differentiable, with a derivative process $\dot Y(t)$ of finite variance satisfying
\begin{equation*}
\lim_{\Delta t\to0}\mathbb E\!\left[
\left(\frac{Y(t+\Delta t)-Y(t)}{\Delta t}-\dot Y(t)\right)^2
\right]=0.
\end{equation*}
To express the derivative variance in terms of temporal correlation, let $C_G(\tau)=\operatorname{Cov}[G(t),G(t+\tau)]$ denote the autocovariance of a stationary process $G(t)$ at time separation $\tau$. Mean-square differentiability of $Y(t)$ ensures that $C_Y(\tau)$ has a finite second derivative at $\tau=0$, giving
\begin{equation}
\sigma_{\dot Y}^2 = \operatorname{Var}[\dot Y(t)] = -C_Y''(0).
\label{eq:sigYdot}
\end{equation}
The standard deviation $\sigma_{\dot Y}$ quantifies fluctuations in the instantaneous rate of change of log-irradiance and has units of inverse seconds. It can be obtained from a fitted autocovariance or temporal power spectrum of measured log-irradiance.

For the pointing gain, let $X_1(t)$ and $X_2(t)$ denote the horizontal and vertical displacements of the beam center from the aperture center at the receiver plane. We model these components as independent stationary Gaussian processes with common standard deviation $\sigma>0$ and means $(\mu_1,\mu_2)$. The boresight offset $s=\sqrt{\mu_1^2+\mu_2^2}$ is the distance between the mean beam position and the aperture center, and $R(t)=\sqrt{X_1^2(t)+X_2^2(t)}$ is the radial displacement process. At a given time, $X_1,X_2,R$ denote the random variables and $x_1,x_2,r$ their values, with $r=\sqrt{x_1^2+x_2^2}$. The Rician PDF of $R$ is
\begin{equation}
f_R(r) = \frac{r}{\sigma^2}\exp\!\left(-\frac{r^2+s^2}{2\sigma^2}\right) I_0\!\left(\frac{rs}{\sigma^2}\right),\quad r\ge 0,
\label{eq:rician}
\end{equation}
where $I_0(\cdot)$ is the zeroth-order modified Bessel function of the first kind.

To relate radial displacement to collected power, we adopt the equivalent-beamwidth approximation for a displaced Gaussian beam~\cite{farid2007},
\begin{equation}
h_p(t) = A_0 \exp\!\left(-\frac{2R^2(t)}{w_{\mathrm{eq}}^2}\right),
\label{eq:hp_def}
\end{equation}
where $0<A_0\le 1$ is the collected power fraction at perfect alignment and $w_{\mathrm{eq}}>0$ is the equivalent beamwidth. For a fixed beam and receiver aperture, both parameters are constant and $h_p(t)$ depends on time only through $R(t)$. All exact expressions below refer to this pointing-loss approximation.

Define $\gamma=w_{\mathrm{eq}}/(2\sigma)$ as the beamwidth relative to the jitter amplitude. For zero boresight ($s=0$), the pointing-loss relation in \eqref{eq:hp_def} gives a pointing-gain PDF with a simple power-law form,
\begin{equation}
f_{h_p}(h) = \frac{\gamma^2}{A_0^{\gamma^2}}\, h^{\gamma^2-1},\qquad 0<h<A_0.
\label{eq:hp_pdf}
\end{equation}
In this zero-boresight case, a larger $\gamma$ means smaller pointing jitter relative to the beamwidth, so severe pointing losses are less likely.

The time variation of $h_p(t)$ depends on how rapidly the beam displacements change. As with $Y(t)$, we assume that both displacement components are mean-square differentiable. Their horizontal and vertical velocities $\dot X_1(t)$ and $\dot X_2(t)$ have common finite variance
\begin{equation}
\begin{aligned}
\eta^2 &= \operatorname{Var}[\dot X_1(t)] = \operatorname{Var}[\dot X_2(t)]\\
&= -C_{X_1}''(0) = -C_{X_2}''(0),
\end{aligned}
\label{eq:eta}
\end{equation}
where $C_{X_1}(\tau)$ and $C_{X_2}(\tau)$ are the displacement autocovariance functions. The velocity standard deviation $\eta$ has units of displacement per second and can be determined from a temporal autocovariance model or a measured displacement spectrum at the receiver plane. Using platform-vibration data requires a model relating platform motion to beam displacement.

We quantify fading events through crossings of the channel-gain threshold $h_0>0$ required for reception. A downward crossing marks entry into a fade, while an upward crossing marks its end. The one-sided LCR is the ensemble mean number of crossings in a given direction per unit time, and stationarity makes the mean upcrossing and downcrossing rates equal. For an ergodic channel, this ensemble rate also equals the long-time crossing frequency of a channel trace.

To apply Rice's formula~\cite{rice1944}, we additionally assume that the time traces of $H(t)$ are continuously differentiable with probability one, so that the instantaneous derivative $\dot H(t)$ exists and is continuous. When at least one of the derivative variances $\sigma_{\dot Y}^2$ and $\eta^2$ is positive, the upcrossing rate under the stated channel model is
\begin{equation}
L_H(h_0) = \int_0^{\infty} \dot h\, f_{H,\dot H}(h_0,\dot h)\, d\dot h,
\label{eq:rice}
\end{equation}
where $f_{H,\dot H}$ is the joint PDF of the channel gain and its time derivative, and $\dot h$ denotes a value of $\dot H$. Because the integral weights positive values of $\dot h$ by the joint density at $H=h_0$, it counts upward crossings only. Section~\ref{sec:unified} evaluates this integral by conditioning on the beam displacement.

We define two quasi-static limits to isolate the crossings produced by each source of time variation. In the quasi-static pointing (QP) limit, $\eta\to0$ with $\sigma_{\dot Y}>0$ fixed, so turbulence produces the crossings and the resulting LCR is denoted by $L_H^{(\mathrm{QP})}$. In the quasi-static turbulence (QT) limit, $\sigma_{\dot Y}\to0$ with $\eta>0$ fixed, so pointing motion produces the crossings and the resulting LCR is denoted by $L_H^{(\mathrm{QT})}$. Each superscript identifies the gain whose time variation is neglected.

We take each quasi-static limit after long-time averaging, with both marginal gain distributions fixed. The crossing rate is first evaluated for the stationary ergodic channel with both gains varying, so it averages over turbulence and pointing states according to their probabilities. Letting the relevant derivative variance then tend to zero removes one source of time variation while retaining the corresponding random gain distribution. Each limiting LCR is therefore an ensemble average over both gains and is exact in its own limit.

Under the Gaussian and independence assumptions above, the joint distribution of $H(t)$ and $\dot H(t)$ at a given instant depends on the temporal dynamics only through $\sigma_{\dot Y}^2$ and $\eta^2$ once the marginal gain distributions are fixed. These two derivative variances therefore suffice to calculate the composite LCR and its two quasi-static limits. Section~\ref{sec:results} specifies autocovariance functions and coherence times $\tau_a$ and $\tau_p$ for generating the turbulence log-gain and beam displacement traces.

\section{Exact and Quasi-Static LCRs}
\label{sec:composite}
We derive the exact composite LCR and its two quasi-static limits, retaining both the turbulence and pointing gain distributions. These rates enter the RSS error bounds and the sufficient condition for using a single limiting rate.

\subsection{Unified LCR for Arbitrary Time Scales}
\label{sec:unified}
To simplify the LCR calculation, we define the logarithmic channel gain $Z(t)=\ln H(t)$ and threshold $z_0=\ln h_0$. Since the logarithm is strictly increasing, $Z$ and $H$ cross their respective thresholds at the same times and in the same direction. Equations~\eqref{eq:composite} and \eqref{eq:hp_def} turn the product of the turbulence and pointing gains into a sum,
\begin{equation*}
Z(t)=Y(t)+\ln A_0-\frac{2R^2(t)}{w_{\mathrm{eq}}^2}.
\end{equation*}

Conditioning on the current radial displacement $R=r$ fixes the pointing gain. Define $T=\ln(h_0/A_0)$. At radius $r$, reaching $H=h_0$ requires $Y=T+2r^2/w_{\mathrm{eq}}^2$. Here, $T$ is the turbulence log-gain required at perfect alignment ($h_p=A_0$), while $2r^2/w_{\mathrm{eq}}^2$ is the additional log-gain needed to compensate for pointing loss. Because turbulence and pointing are independent, the conditional density of $Z$ at $z_0$ is
\begin{equation}
f_{Z\mid R}(z_0\mid r)
=f_Y\!\left(T+\frac{2r^2}{w_{\mathrm{eq}}^2}\right).
\label{eq:conditional_threshold_density}
\end{equation}
Here, $f_Y$ is the Gaussian PDF with mean $\mu_Y$ and variance $\sigma_Y^2$.

Differentiating $Z(t)$ gives
\begin{equation*}
\dot Z=\dot Y-\frac{4R}{w_{\mathrm{eq}}^2}\dot R.
\end{equation*}
The first term describes turbulence fluctuations, while the second describes the change caused by beam motion.

For each stationary, mean-square differentiable Gaussian process $G\in\{Y,X_1,X_2\}$, $(G,\dot G)$ is jointly Gaussian. Stationarity gives $\mathbb E[\dot G]=0$, while the even autocovariance gives $\operatorname{Cov}(G,\dot G)=C_G'(0)=0$. Thus, each process is independent of its derivative at the same instant. Mutual independence of the driving processes further implies that $\dot Y\sim\mathcal N(0,\sigma_{\dot Y}^2)$ and $\dot X_1,\dot X_2\sim\mathcal N(0,\eta^2)$ are mutually independent and independent of $(Y,X_1,X_2)$.

For $R>0$, the radial velocity is $\dot R=(X_1\dot X_1+X_2\dot X_2)/R$. Given $(X_1,X_2)=(x_1,x_2)$ with $r=\sqrt{x_1^2+x_2^2}>0$, $\dot R$ is Gaussian with mean zero and variance $\eta^2[(x_1/r)^2+(x_2/r)^2]=\eta^2$. Thus, $\dot R$ is independent of $(X_1,X_2)$, and hence of $R$, at the same instant for any boresight offset $s\ge0$. For $\eta>0$, their joint density is
\begin{equation}
f_{R,\dot R}(r,\dot r) = f_R(r)\cdot \frac{1}{\sqrt{2\pi}\,\eta}\exp\!\left(-\frac{\dot r^2}{2\eta^2}\right),
\label{eq:joint_r}
\end{equation}
where $\dot r$ denotes a value of the random radial velocity $\dot R$ and $f_R$ is given by \eqref{eq:rician}.

Given $R=r$, the two terms in $\dot Z$ are independent zero-mean Gaussian variables, giving
\begin{equation}
\sigma_{\dot Z}^{2}(r)
\triangleq \operatorname{Var}[\dot Z\mid R=r]
=\sigma_{\dot Y}^{2}+\frac{16r^{2}\eta^{2}}{w_{\mathrm{eq}}^{4}}.
\label{eq:condvar}
\end{equation}
Conditioning further on $Z=z_0$ fixes $Y$ but leaves the joint conditional distribution of $(\dot Y,\dot R)$ unchanged. Hence, $\dot Z\mid(Z=z_0,R=r)\sim\mathcal N(0,\sigma_{\dot Z}^2(r))$, where $\sigma_{\dot Z}(r)$ is the conditional standard deviation of the log-gain derivative.

Because $Z$ and $H$ cross their thresholds at the same instants, Rice's formula \eqref{eq:rice} can be applied to $Z$ at $z_0$. Conditioned on $R=r$ and $Z=z_0$, it requires the mean of the positive part of the log-gain derivative. Writing $\dot z$ for a value of $\dot Z$, the conditional Gaussian distribution of $\dot Z$ gives
\begin{equation*}
\begin{aligned}
&\mathbb E[\max(\dot Z,0)\mid Z=z_0,R=r]\\
&\quad=\int_0^\infty \dot z\,f_{\dot Z\mid Z,R}(\dot z\mid z_0,r)\,d\dot z
=\frac{\sigma_{\dot Z}(r)}{\sqrt{2\pi}}.
\end{aligned}
\end{equation*}
Multiplying this conditional mean by the threshold density $f_{Z\mid R}(z_0\mid r)$ gives the crossing rate conditioned on $R=r$, and averaging over the radial density $f_R(r)$ yields the following unified LCR.

\begin{proposition}[Unified LCR]
\label{prop:unified}
Under the assumptions in Section~\ref{sec:model}, the one-sided LCR of the composite channel in \eqref{eq:composite} at threshold $h_0>0$ is
\begin{align}
L_H(h_0)
&=\int_0^\infty \mathbb E[\max(\dot Z,0)\mid Z=z_0,R=r]\nonumber\\
&\quad\times f_{Z\mid R}(z_0\mid r)\,f_R(r)\,dr\nonumber\\
&=\frac{1}{\sqrt{2\pi}}\int_0^\infty
\sigma_{\dot Z}(r)\,f_{Z\mid R}(z_0\mid r)\,f_R(r)\,dr
\label{eq:unified}\\
&=\frac{1}{\sqrt{2\pi}}\int_0^\infty \sigma_{\dot Z}(r)\,
f_Y\!\left(T+\frac{2r^2}{w_{\mathrm{eq}}^2}\right)
f_R(r)\,dr,\nonumber
\end{align}
where $\sigma_{\dot Z}(r)$ is given by \eqref{eq:condvar}. The last equality uses the conditional threshold density in \eqref{eq:conditional_threshold_density}.
\end{proposition}

In \eqref{eq:unified}, the derivative variances enter only through the conditional standard deviation $\sigma_{\dot Z}(r)$ in \eqref{eq:condvar}. Letting either derivative variance tend to zero with the other fixed and positive therefore changes only this factor, leaving the threshold density and radial density unchanged.

\subsection{Quasi-Static Pointing}
\label{sec:quasistatic_pointing}
The QP limit gives the crossing rate when pointing motion can be neglected while the pointing-gain distribution is retained. As $\eta\to0$ with $\sigma_{\dot Y}>0$ fixed, \eqref{eq:condvar} gives $\sigma_{\dot Z}(r)\to\sigma_{\dot Y}$. Substitution into \eqref{eq:unified} yields
\begin{equation}
L_H^{(\mathrm{QP})}(h_0)
= \frac{\sigma_{\dot Y}}{\sqrt{2\pi}}
\int_0^{\infty}
f_Y\!\left(T+\frac{2r^2}{w_{\mathrm{eq}}^2}\right)
f_R(r)\,dr.
\label{eq:lcr_case1_boresight}
\end{equation}
Turbulence produces the crossings at each fixed pointing gain, and the radial density weights these rates according to how often each pointing state occurs.

For zero boresight, we can evaluate this average in closed form by integrating over the pointing gain instead of radial displacement. Let $x_p=A_0e^{-2r^2/w_{\mathrm{eq}}^2}$ denote a value of $h_p$. At this pointing gain, the composite threshold $h_0$ is reached when the turbulence log-gain equals $\ln(h_0/x_p)$, so the conditional crossing rate is $\sigma_{\dot Y}f_Y(\ln(h_0/x_p))/\sqrt{2\pi}$. Averaging over $0<x_p<A_0$ with the power-law PDF in \eqref{eq:hp_pdf} gives
\begin{equation}
\begin{aligned}
L_H^{(\mathrm{QP})}(h_0)
&=\frac{\sigma_{\dot Y}}{\sqrt{2\pi}}
\int_0^{A_0} f_Y\!\left(\ln\frac{h_0}{x_p}\right)f_{h_p}(x_p)\,dx_p\\
&=\frac{\sigma_{\dot Y}\gamma^2}{\sqrt{2\pi}}\,\mathcal B(h_0),
\end{aligned}
\label{eq:lcr_case1}
\end{equation}
where the factor
\begin{equation}
\mathcal B(h_0)
\triangleq\frac{1}{A_0^{\gamma^2}}
\int_0^{A_0}x_p^{\gamma^2-1}
 f_Y\!\left(\ln\frac{h_0}{x_p}\right)\,dx_p
\label{eq:uncond_int_case1}
\end{equation}
collects the threshold dependence and both gain distributions.

Substituting $u=\ln(h_0/x_p)$ in \eqref{eq:uncond_int_case1} gives $x_p=h_0e^{-u}$ and $dx_p=-x_p\,du$. Reversing the integration limits cancels the minus sign and yields
\begin{equation*}
\mathcal B(h_0)
=\left(\frac{h_0}{A_0}\right)^{\gamma^2}
\int_T^\infty e^{-\gamma^2u}f_Y(u)\,du.
\end{equation*}
Completing the square expresses the integrand as a constant times a Gaussian density:
\begin{equation*}
\begin{aligned}
e^{-\gamma^2u}&f_Y(u)
=e^{-\gamma^2\mu_Y+\gamma^4\sigma_Y^2/2} \\
&\times\frac{1}{\sqrt{2\pi}\sigma_Y}\exp\!\left[
-\frac{\bigl[u-(\mu_Y-\gamma^2\sigma_Y^2)\bigr]^2}
{2\sigma_Y^2}
\right].
\end{aligned}
\end{equation*}
Set $\xi=[u-(\mu_Y-\gamma^2\sigma_Y^2)]/\sigma_Y$, so $du=\sigma_Y\,d\xi$. With
\begin{equation}
d_h=\frac{\mu_Y-\gamma^2\sigma_Y^2-T}{\sigma_Y},
\label{eq:second_moment_tail_parameters}
\end{equation}
the lower integration limit becomes $-d_h$, while the upper limit remains $\infty$. Let $\varphi(\xi)=e^{-\xi^2/2}/\sqrt{2\pi}$ and $\Phi(\xi)=\int_{-\infty}^\xi\varphi(v)\,dv$ denote the standard normal PDF and cumulative distribution function (CDF), respectively. Symmetry gives $\int_{-d_h}^{\infty}\varphi(\xi)\,d\xi=\Phi(d_h)$, yielding
\begin{equation}
\mathcal B(h_0)
= \left(\frac{h_0}{A_0}\right)^{\gamma^2}
e^{-\gamma^2\mu_Y+\gamma^4\sigma_Y^2/2}
\Phi(d_h).
\label{eq:B_def}
\end{equation}
Together, \eqref{eq:lcr_case1} and \eqref{eq:B_def} give the exact zero-boresight QP-LCR without numerical integration.

\subsection{Quasi-Static Turbulence}
\label{sec:quasistatic_turbulence}
The QT limit isolates crossings caused by pointing motion while retaining the turbulence gain distribution. After long-time averaging, we let $\sigma_{\dot Y}\to0$ with $\eta>0$ fixed and both marginal gain distributions unchanged, including the turbulence log-gain variance $\sigma_Y^2$. Equation~\eqref{eq:condvar} then gives $\sigma_{\dot Z}(r)\to4r\eta/w_{\mathrm{eq}}^2$, and substitution into \eqref{eq:unified} yields
\begin{equation}
\begin{aligned}
L_H^{(\mathrm{QT})}(h_0)
\!=\!\frac{\eta}{\sqrt{2\pi}}
\int_0^\infty \!\! \frac{4r}{w_{\mathrm{eq}}^2}
f_Y\!\left(T+\frac{2r^2}{w_{\mathrm{eq}}^2}\right)
f_R(r)\,dr.
\end{aligned}
\label{eq:lcr_case2_radial}
\end{equation}
At radius $r$, $f_Y$ is evaluated at the log-gain required for $H=h_0$, while $f_R(r)$ weights that radial state. The factor $4r/w_{\mathrm{eq}}^2$ converts radial speed into the magnitude of the pointing log-gain derivative.

For zero boresight, the radial density reduces to the Rayleigh form $f_R(r)=(r/\sigma^2)e^{-r^2/(2\sigma^2)}$. Substituting this density and the Gaussian density of $Y$ into \eqref{eq:lcr_case2_radial} gives
\begin{equation*}
\begin{aligned}
&L_H^{(\mathrm{QT})}(h_0)
=\frac{\eta}{2\pi\sigma_Y\sigma^2}
\int_0^\infty\frac{4r^2}{w_{\mathrm{eq}}^2}\\
&\quad\times\exp\!\left[
-\frac{r^2}{2\sigma^2}
-\frac{\left(T+2r^2/w_{\mathrm{eq}}^2-\mu_Y\right)^2}
{2\sigma_Y^2}
\right]dr.
\end{aligned}
\end{equation*}
To simplify the integral, we introduce $x=2r^2/(w_{\mathrm{eq}}^2\sigma_Y)$.
The term $2r^2/w_{\mathrm{eq}}^2$ is the logarithmic pointing loss. Dividing it by $\sigma_Y$ expresses this loss in units of the turbulence log-gain standard deviation. Here, $x\ge0$ is zero at perfect alignment, and $x=1$ represents a logarithmic pointing loss of $\sigma_Y$. Since $H=A_0e^{Y-\sigma_Yx}$ at radius $r$, the threshold condition $H=h_0$ requires
\begin{equation*}
Y=T+\sigma_Yx,\qquad
\frac{Y-\mu_Y}{\sigma_Y}=\frac{T-\mu_Y}{\sigma_Y}+x.
\end{equation*}
Thus, $x$ is the increase in the required standardized log-gain $(Y-\mu_Y)/\sigma_Y$ above its perfect-alignment value $(T-\mu_Y)/\sigma_Y$. The change of variable gives
\begin{equation*}
r=w_{\mathrm{eq}}\sqrt{\frac{\sigma_Yx}{2}},\qquad
\frac{4r}{w_{\mathrm{eq}}^2}\,dr=\sigma_Y\,dx.
\end{equation*}
The factors outside the exponential transform as
\begin{equation*}
\frac{1}{\sigma_Y}\frac{4r^2}{w_{\mathrm{eq}}^2}\,dr
=r\,dx
=\frac{w_{\mathrm{eq}}\sqrt{\sigma_Y}}{\sqrt{2}}x^{1/2}\,dx.
\end{equation*}
Multiplying by the remaining prefactor $\eta/(2\pi\sigma^2)$ gives the coefficient of the normalized integral below. Using $\gamma^2=w_{\mathrm{eq}}^2/(4\sigma^2)$ gives $r^2/(2\sigma^2)=\gamma^2\sigma_Yx$. The two exponent terms can therefore be written and expanded as
\begin{equation}
\begin{aligned}
-\gamma^2\sigma_Yx-\frac{(T+\sigma_Yx-\mu_Y)^2}{2\sigma_Y^2}=-\frac{x^2}{2}+d_hx-\frac{(T-\mu_Y)^2}{2\sigma_Y^2},
\end{aligned}
\label{eq:qt_normalized_exponent}
\end{equation}
where $d_h$ is defined in \eqref{eq:second_moment_tail_parameters}. Normalizing by $\sigma_Y$ gives the Gaussian quadratic term the standard form $-x^2/2$. Substituting the transformed prefactor and exponent yields
\begin{equation}
\begin{aligned}
L_H^{(\mathrm{QT})}(h_0)
=\frac{\eta w_{\mathrm{eq}}\sqrt{\sigma_Y}}
{2\sqrt{2}\,\pi\sigma^2}
 &e^{-(T-\mu_Y)^2/(2\sigma_Y^2)}\\
&\times\int_0^\infty x^{1/2}e^{-x^2/2+d_hx}\,dx.
\end{aligned}
\label{eq:lcr_qt_normalized_integral}
\end{equation}
The remaining integral has the standard representation
\begin{equation*}
\int_0^\infty x^{1/2}e^{-x^2/2+d_hx}\,dx
=\frac{\sqrt{\pi}}{2}e^{d_h^2/4}D_{-3/2}(-d_h).
\end{equation*}
Here, $D_\nu(\cdot)$ is the parabolic cylinder function~\cite[Eqs.~12.2.5 and 12.5.1]{dlmf_bessel}, and its order $-3/2$ follows from the factor $x^{1/2}$. To express the result in the original channel parameters, we use
\begin{equation}
\begin{aligned}
-\frac{(T-\mu_Y)^2}{2\sigma_Y^2}+\frac{d_h^2}{4}
=\gamma^2T-\gamma^2\mu_Y
+\frac{\gamma^4\sigma_Y^2}{2}-\frac{d_h^2}{4}.
\end{aligned}
\label{eq:qt_final_exponent}
\end{equation}
Together with $e^{\gamma^2T}=(h_0/A_0)^{\gamma^2}$ and $w_{\mathrm{eq}}/(4\sigma^2)=\gamma^2/w_{\mathrm{eq}}$, this gives
\begin{equation}
\begin{aligned}
L_H^{(\mathrm{QT})}&(h_0)
=\frac{\eta\gamma^2\sqrt{\sigma_Y}}
{w_{\mathrm{eq}}\sqrt{2\pi}}
\left(\frac{h_0}{A_0}\right)^{\gamma^2}\\
&\quad\times
\exp\!\left(-\gamma^2\mu_Y+\frac{\gamma^4\sigma_Y^2}{2}
-\frac{d_h^2}{4}\right)
D_{-3/2}(-d_h).
\end{aligned}
\label{eq:lcr_qt_closed_form}
\end{equation}
Equation~\eqref{eq:lcr_qt_closed_form} evaluates \eqref{eq:lcr_case2_radial} exactly for every $h_0>0$ in the zero-boresight QT limit. Together with \eqref{eq:lcr_case1}, it gives both zero-boresight limiting rates without numerical integration.

In the QT limit, only the pointing contribution to $\dot Z$ remains, so turbulence enters the radial integral only through the log-gain density $f_Y$. The radial QT integral in \eqref{eq:lcr_case2_radial} therefore also applies to other turbulence distributions with a density on $h_a>0$, with $f_Y$ replaced by the density of the corresponding log-gain $Y=\ln h_a$. Under the same pointing model and averaging order, this extension requires independence of turbulence and pointing and a finite integral. The zero-boresight closed forms, fully dynamic LCR, and error guarantees derived here retain the lognormal turbulence model.

\section{RSS Bounds and Limiting-Rate Criteria}
\label{sec:bounds}
\label{sec:sharp_rss}
We combine a weighted-sum upper bound with the RSS lower bound to obtain a uniform error guarantee, a corrected estimate, and a sufficient condition for using the larger quasi-static limiting LCR alone. Throughout this section, we use the channel model in Section~\ref{sec:model} and assume that at least one of the turbulence and pointing derivative variances is positive, so that the channel varies with time.

\subsection{Conditional Representation and General Bounds}
The exact and limiting LCRs differ only in the factor $\sigma_{\dot Z}(r)$ in \eqref{eq:unified}. To compare them as averages under a common distribution, we collect the remaining factors into the nonnegative weight
\begin{equation*}
d\nu(r)=\frac{1}{\sqrt{2\pi}}\,
f_{Z\mid R}(z_0\mid r)f_R(r)\,dr.
\end{equation*}
This weight combines the displacement density with the conditional log-gain density at the threshold. To express the weighted integral as an expectation, we normalize the weights by their total,
\begin{equation}
M_h=\int_0^\infty d\nu(r),\qquad
dP_h(r)=\frac{d\nu(r)}{M_h}.
\label{eq:threshold_measure}
\end{equation}
The normalized weights integrate to one, while $M_h$ retains the original scale. Since $M_h=f_Z(z_0)/\sqrt{2\pi}$, Bayes' rule identifies $P_h$ as the distribution of $R$ conditioned on $Z=z_0$, equivalently on $H=h_0$.

We write $\mathbb E_h$ for expectation under $P_h$. Substituting $d\nu=M_h\,dP_h$ into \eqref{eq:unified} expresses the LCR as the conditional average of $\sigma_{\dot Z}(R)$ multiplied by $M_h$,
\begin{equation*}
L_H=M_h\int_0^\infty \sigma_{\dot Z}(r)\,dP_h(r)
=M_h\mathbb E_h[\sigma_{\dot Z}(R)].
\end{equation*}
Let $a=\sigma_{\dot Y}$, $c=4\eta/w_{\mathrm{eq}}^2$, and $m_h=\mathbb E_h[R]$. Using $\sigma_{\dot Z}(r)=\sqrt{a^2+c^2r^2}$ from \eqref{eq:condvar}, together with its QP and QT limits, gives
\begin{align}
L_H&=M_h\mathbb E_h\sqrt{a^2+c^2R^2},\nonumber\\
L_H^{(\mathrm{QP})}&=M_h a,\qquad
L_H^{(\mathrm{QT})}=M_h c m_h.
\label{eq:threshold_rate_moments}
\end{align}
Both quasi-static limits preserve the marginal gain distributions, so all three rates share $M_h$ and $P_h$ and differ only in the conditional standard deviations of $\dot Z$ used in the averages. Since $M_h$ cancels from relative-error ratios, inequalities for the conditional averages directly bound the approximation errors.

The RSS approximation combines the limiting rates as
\begin{equation*}
L_{\mathrm{RSS}}=\sqrt{\left(L_H^{(\mathrm{QP})}\right)^2+\left(L_H^{(\mathrm{QT})}\right)^2}
=M_h\sqrt{a^2+c^2m_h^2}.
\end{equation*}
Thus, $L_{\mathrm{RSS}}$ replaces the radius $R$ inside the square root by its conditional mean $m_h$, whereas the exact LCR $L_H$ averages the square root under $P_h$. Since $\sqrt{a^2+c^2r^2}$ is a convex function of $r$, Jensen's inequality makes $L_{\mathrm{RSS}}$ a lower bound on $L_H$. Applying $\sqrt{a^2+c^2r^2}\le a+cr$ before averaging gives the sum upper bound. Together with Cauchy--Schwarz, these relations give the product-process bounds~\cite{dester2025,dester2026}
\begin{equation}
L_{\mathrm{RSS}}\le L_H\le L_H^{(\mathrm{QP})}+L_H^{(\mathrm{QT})}
\le\sqrt{2}\,L_{\mathrm{RSS}}.
\label{eq:lcr_bounds}
\end{equation}
RSS recovers the exact limiting rate when either $a$ or $c$ vanishes, that is, in either quasi-static limit. However, the sum upper bound permits relative RSS underestimation up to $1-1/\sqrt2\approx29.29\%$. We next use the structure of the threshold-conditioned radial distribution $P_h$ to obtain a tighter upper bound in terms of the same two limiting rates.

\subsection{Weighted-Sum Upper Bound and Uniform RSS Guarantee}
To sharpen the sum upper bound, we introduce a dimensionless Rayleigh comparison variable $S$ with mean one and density
\begin{equation*}
f_S(u)=\frac{\pi}{2}u\exp\!\left(-\frac{\pi u^2}{4}\right),\quad u>0,
\qquad \mathbb E[S]=1.
\end{equation*}
The comparison variable $S$ is used only to bound averages under the threshold-conditioned radial distribution $P_h$; it does not add another source of channel randomness.
\begin{proposition}[Weighted-sum upper bound]
\label{prop:sharp_upper}
Assume the independent, stationary, differentiable Gaussian processes of Section~\ref{sec:model}, with $\sigma_Y^2>0$, $\sigma>0$, $w_{\mathrm{eq}}>0$, and $0<A_0\le1$. The position variances are equal across the two displacement axes, as are the derivative variances, as specified in \eqref{eq:rician} and \eqref{eq:eta}. For every $h_0>0$, finite boresight $s\ge0$, and nonnegative parameters $a=\sigma_{\dot Y}$ and $c=4\eta/w_{\mathrm{eq}}^2$ that are not both zero, define
\begin{align}
U_H(h_0)&=\mathbb E\sqrt{\left(L_H^{(\mathrm{QP})}\right)^2
+\left(L_H^{(\mathrm{QT})}\right)^2S^2}\nonumber\\
&=L_H^{(\mathrm{QP})}+L_H^{(\mathrm{QT})}\operatorname{erfcx}
\!\left(\frac{\sqrt\pi L_H^{(\mathrm{QP})}}{2L_H^{(\mathrm{QT})}}\right),
\label{eq:sharp_upper_def}\\
\operatorname{erfcx}(x)&=e^{x^2}\operatorname{erfc}(x),\qquad x\ge0.
\label{eq:erfcx_def}
\end{align}
Here, $\operatorname{erfc}$ denotes the complementary error function, and $\operatorname{erfcx}$ denotes its exponentially scaled form. The expectation is over $S$, with both limiting rates evaluated at the same threshold and marginal distributions as $L_H$. For $L_H^{(\mathrm{QT})}>0$, evaluating this expectation gives the closed form in \eqref{eq:sharp_upper_def}. The $\operatorname{erfcx}$ weight in \eqref{eq:sharp_upper_def} lies in $(0,1]$ and depends only on the ratio of the two limiting rates, refining the sum upper bound as
\begin{equation}
L_{\mathrm{RSS}}\le L_H(h_0)\le U_H(h_0)
\le L_H^{(\mathrm{QP})}+L_H^{(\mathrm{QT})}.
\label{eq:sharp_interval}
\end{equation}
If either limiting rate is zero, the expectation reduces to the remaining rate, which equals the exact LCR. The closed form is interpreted by continuity when $L_H^{(\mathrm{QT})}=0$. The upper bound is sharp over the stated model family: for any fixed positive ratio of the two limiting rates, model parameters can be chosen so that $L_H/U_H$ approaches one.
\end{proposition}
\begin{IEEEproof}
Set $R_*=m_hS$, so the comparison Rayleigh radius has the same mean $m_h=\mathbb E_h[R]$ as $R$ under $P_h$. Using the log-concavity of the density of $R^2$ under $P_h$, Appendix~\ref{app:sharp_upper} shows that the conditional density of $R$ exceeds the comparison Rayleigh density on an intermediate interval of radii and is smaller outside it. This sign pattern, together with the common mean, makes the average of the convex function $\sqrt{a^2+c^2r^2}$ under $P_h$ no greater than under the comparison distribution, giving
\begin{equation*}
L_H=M_h\mathbb E_h\!\left[\sqrt{a^2+c^2R^2}\right]
\le M_h\mathbb E\!\left[\sqrt{a^2+c^2R_*^2}\right]=U_H.
\end{equation*}
Using $R_*=m_hS$ and \eqref{eq:threshold_rate_moments} gives the expectation in \eqref{eq:sharp_upper_def}; evaluating it gives the stated closed form. The appendix also proves sharpness. The remaining inequalities in \eqref{eq:sharp_interval} follow from \eqref{eq:lcr_bounds} and $\operatorname{erfcx}(x)\le1$ for $x\ge0$.
\end{IEEEproof}

The unequal roles of the two limiting rates in $U_H$ reflect the conditional variance of $\dot Z$. Turbulence contributes the constant $a^2$, while pointing contributes $c^2R^2$, which depends on displacement. Accordingly, $S$ multiplies only the QT rate in the comparison expectation.

Once the two limiting rates are known, \eqref{eq:sharp_upper_def} requires no additional integration. In particular, their zero-boresight closed forms in \eqref{eq:lcr_case1} and \eqref{eq:lcr_qt_closed_form} give both RSS and $U_H$ without quadrature.

The bounds $L_{\mathrm{RSS}}\le L_H\le U_H$ in \eqref{eq:sharp_interval} give an RSS underestimation limit of $1-L_{\mathrm{RSS}}/U_H$ for each threshold and channel setting. Finding the largest value of $U_H/L_{\mathrm{RSS}}$ across the stated model family yields a uniform RSS error guarantee.
\begin{proposition}[Uniform RSS error guarantee]
\label{prop:rss_certificate}
Under the assumptions of Proposition~\ref{prop:sharp_upper}, let $\rho=L_H^{(\mathrm{QP})}/L_H^{(\mathrm{QT})}$ denote the ratio of the two limiting rates when $L_H^{(\mathrm{QT})}>0$. The ratio $U_H/L_{\mathrm{RSS}}$ depends only on $\rho$, and its maximum over $\rho\ge0$ is
\begin{equation}
C_* = \max_{\rho\ge0}
\frac{\rho+\operatorname{erfcx}(\sqrt\pi\rho/2)}{\sqrt{1+\rho^2}},
\label{eq:rss_global_constant}
\end{equation}
with $C_*\simeq1.033$. The relative RSS underestimation satisfies
\begin{equation}
0\le\frac{L_H-L_{\mathrm{RSS}}}{L_H}
\le1-C_*^{-1}<0.0321.
\label{eq:rss_error_guarantee}
\end{equation}
The constant $1-C_*^{-1}$ is sharp as a supremum over the stated model family.
\end{proposition}
\begin{IEEEproof}
For $L_H^{(\mathrm{QT})}>0$, dividing \eqref{eq:sharp_upper_def} by $L_{\mathrm{RSS}}$ expresses $U_H/L_{\mathrm{RSS}}$ as the function of $\rho$ in \eqref{eq:rss_global_constant}. Appendix~\ref{app:rss_constant} proves analytically that this function has a unique maximum $C_*$ at a positive ratio $\rho_*$. Numerical evaluation gives $\rho_*\simeq0.917$, so the largest value of $U_H/L_{\mathrm{RSS}}$ occurs when the two limiting rates are comparable.

Using $U_H/L_{\mathrm{RSS}}\le C_*$ in \eqref{eq:sharp_interval} gives $1\le L_H/L_{\mathrm{RSS}}\le U_H/L_{\mathrm{RSS}}\le C_*$. Taking reciprocals yields $C_*^{-1}\le L_{\mathrm{RSS}}/L_H\le1$, which proves \eqref{eq:rss_error_guarantee}. If either limiting LCR is zero, RSS is exact by continuity.

At the ratio $\rho_*$, Appendix~\ref{app:sharp_upper} constructs channel settings for which $L_H/U_H\to1$. Since $U_H/L_{\mathrm{RSS}}=C_*$ at this ratio, we obtain $L_H/L_{\mathrm{RSS}}\to C_*$, so the relative RSS underestimation approaches $1-C_*^{-1}$. This establishes sharpness over the stated model family.
\end{IEEEproof}

\begin{remark}[Refinement using the conditional second moment]
If the conditional second moment is also available, concavity of the square root in \eqref{eq:threshold_rate_moments} as a function of $R^2$ gives the following Jensen upper bound under the assumptions of Proposition~\ref{prop:sharp_upper}, including any finite boresight offset:
\begin{equation}
\begin{aligned}
L_H\le U_J
&=M_h\sqrt{a^2+c^2\mathbb E_h[R^2]}\\
&=\sqrt{\left(L_H^{(\mathrm{QP})}\right)^2
+\left(L_H^{(\mathrm{QT})}\right)^2
\frac{\mathbb E_h[R^2]}{m_h^2}}.
\end{aligned}
\label{eq:second_moment_bound}
\end{equation}
Evaluating $U_J$ from the two limiting rates requires the normalized conditional second moment $\mathbb E_h[R^2]/m_h^2$. Whereas $U_H$ averages the square root under a mean-matched Rayleigh distribution, $U_J$ moves the expectation inside the square root using the actual conditional second moment. Neither upper bound is uniformly tighter, so we select the smaller value,
\begin{equation}
U_{\min}=\min\{U_H,U_J\}, \,
0\le\frac{L_H-L_{\mathrm{RSS}}}{L_H}
\le1-\frac{L_{\mathrm{RSS}}}{U_{\min}}.
\label{eq:combined_upper}
\end{equation}
Whenever $U_J<U_H$, using $U_{\min}$ tightens the condition-specific RSS underestimation limit in \eqref{eq:combined_upper} without changing $L_{\mathrm{RSS}}$ or the uniform constant $C_*$.
\end{remark}

\subsection{Corrected Estimate and Dominant-Rate Criterion}
To obtain an estimate with a smaller uniform relative-error bound, we combine the lower bound $L_{\mathrm{RSS}}$ and the upper bound $U_H$ in \eqref{eq:sharp_interval} through their geometric mean,
\begin{equation*}
\widehat L_H=\sqrt{L_{\mathrm{RSS}}U_H}.
\end{equation*}
The geometric mean balances the multiplicative ratios to the two endpoints. Taking reciprocals of $L_{\mathrm{RSS}}\le L_H\le U_H$ and multiplying by $\widehat L_H$ yields
\begin{equation*}
\sqrt{\frac{L_{\mathrm{RSS}}}{U_H}}
\le\frac{\widehat L_H}{L_H}
\le\sqrt{\frac{U_H}{L_{\mathrm{RSS}}}}.
\end{equation*}
Using $U_H/L_{\mathrm{RSS}}\le C_*$ bounds $\widehat L_H/L_H$ between $C_*^{-1/2}$ and $C_*^{1/2}$. Because $C_*^{1/2}$ lies farther from one than $C_*^{-1/2}$, we obtain
\begin{equation}
\left|\frac{\widehat L_H}{L_H}-1\right|
\le\sqrt{C_*}-1<0.016434.
\label{eq:corrected_rss}
\end{equation}
This smaller uniform error bound also applies at nonzero boresight. It does not imply a smaller error at every channel setting. The corrected estimate $\widehat L_H$ can lie above or below $L_H$ and can be less accurate than $L_{\mathrm{RSS}}$ when RSS is already close to $L_H$.

The same upper bound $U_H$ also gives a sufficient condition for using the larger limiting rate alone. Define
\begin{equation}
D=\max\{L_H^{(\mathrm{QP})},L_H^{(\mathrm{QT})}\},\quad
q=\frac{\min\{L_H^{(\mathrm{QP})},L_H^{(\mathrm{QT})}\}}{D}.
\label{eq:dominance_ratio}
\end{equation}
Here $0\le q\le1$ is the ratio of the smaller limiting LCR to the larger limiting LCR.
\begin{corollary}[Accuracy of the dominant limiting rate]
\label{cor:dominant_accuracy}
Under the assumptions of Proposition~\ref{prop:sharp_upper},
\begin{equation}
D\le L_H\le D(1+\pi q^2/4).
\label{eq:dominant_rate_bound}
\end{equation}
Consequently,
\begin{equation}
0\le\frac{L_H-D}{L_H}
\le\frac{\pi q^2/4}{1+\pi q^2/4}.
\label{eq:dominant_lcr_error}
\end{equation}
For $0<\epsilon<1$, the simple sufficient condition
\begin{equation}
q\le\sqrt{\frac{4\epsilon}{\pi}}
\label{eq:dominant_tolerance}
\end{equation}
guarantees relative LCR error below $\epsilon$.
\end{corollary}
\begin{IEEEproof}
Since $\mathbb E[S^k]=(4/\pi)^{k/2}\Gamma(1+k/2)$ for $k>-2$, the mean-one Rayleigh variable satisfies $\mathbb E[S^2]=4/\pi$ and $\mathbb E[S^{-1}]=\pi/2$. We apply $\sqrt{1+t}\le1+t/2$ for $t\ge0$ to the expectation in \eqref{eq:sharp_upper_def}.

If $L_H^{(\mathrm{QT})}\ge L_H^{(\mathrm{QP})}$, division by $D=L_H^{(\mathrm{QT})}$ gives
\begin{equation*}
\begin{aligned}
\frac{U_H}{D}
&=\mathbb E\sqrt{S^2+q^2}
=\mathbb E\!\left[S\sqrt{1+\frac{q^2}{S^2}}\right]\\
&\le\mathbb E[S]+\frac{q^2}{2}\mathbb E[S^{-1}]
=1+\frac{\pi q^2}{4}.
\end{aligned}
\end{equation*}
If $L_H^{(\mathrm{QP})}\ge L_H^{(\mathrm{QT})}$, division by $D=L_H^{(\mathrm{QP})}$ instead gives
\begin{equation*}
\begin{aligned}
\frac{U_H}{D}
=\mathbb E\sqrt{1+q^2S^2}
\le1+\frac{q^2}{2}\mathbb E[S^2]
=1+\frac{2q^2}{\pi}
\le1+\frac{\pi q^2}{4}.
\end{aligned}
\end{equation*}
Since $D\le L_{\mathrm{RSS}}\le L_H\le U_H$, both cases give \eqref{eq:dominant_rate_bound}. Taking reciprocals of $L_H/D\le1+\pi q^2/4$ then yields
\begin{equation*}
0\le1-\frac{D}{L_H}
\le1-\frac{1}{1+\pi q^2/4}
=\frac{\pi q^2/4}{1+\pi q^2/4},
\end{equation*}
which proves \eqref{eq:dominant_lcr_error}. Under \eqref{eq:dominant_tolerance}, $\pi q^2/4\le\epsilon$, so this bound is at most $\epsilon/(1+\epsilon)<\epsilon$. When $q=0$, the expectation formula gives $U_H=D=L_H$.
\end{IEEEproof}

Whether \eqref{eq:dominant_tolerance} holds depends on the reception threshold, which affects the relative contributions of turbulence and pointing motion. For positive limiting rates, \eqref{eq:threshold_rate_moments} gives $\rho=\sigma_{\dot Y}w_{\mathrm{eq}}^2/(4\eta m_h)$ and $q=\min\{\rho,\rho^{-1}\}$, where $m_h$ is the mean radial displacement conditioned on $H=h_0$. The conditional standard deviation of the pointing log-gain derivative is proportional to radial displacement. Thus, a threshold that gives greater weight to large-radius states increases the relative pointing contribution, even when the process coherence times remain fixed. The threshold and both gain distributions enter this comparison through $m_h$.

At the threshold of interest, \eqref{eq:dominant_tolerance} certifies when the larger limiting LCR alone meets a prescribed relative-error tolerance. For example, $q\le0.11$ guarantees relative error below 1\%. The criterion in \eqref{eq:dominant_tolerance} is sufficient: failure to satisfy it does not imply that the relative error of the larger limiting LCR exceeds the prescribed tolerance.

The RSS approximation provides a uniform underestimation guarantee below 3.21\%, whereas $\widehat L_H$ provides a uniform two-sided relative-error bound below 1.65\%. At a given threshold, one can therefore choose among the larger limiting LCR $D$, $L_{\mathrm{RSS}}$, and $\widehat L_H$ by checking whether \eqref{eq:dominant_tolerance} holds for the required relative-error tolerance and whether either uniform guarantee meets that tolerance. When $\mathbb E_h[R^2]$ is available, \eqref{eq:combined_upper} can further tighten the condition-specific RSS underestimation limit without changing $L_{\mathrm{RSS}}$.

\section{Numerical Results}
\label{sec:results}

We first compare analytical LCRs with time-domain Gaussian-process simulations under the specified temporal model. We then evaluate approximation errors using converged numerical integration as the reference, so these errors do not include simulation uncertainty. The comparisons cover selected channel conditions; Proposition~\ref{prop:rss_certificate} guarantees an RSS underestimation below 3.21\% throughout the stated model family.

\subsection{Time-Domain Simulations}
\label{sec:time_domain_simulations}
We generate the driving processes $G\in\{Y,X_1,X_2\}$ by spectral synthesis, which approximates the target autocovariance $C_G(\tau)=\operatorname{Var}[G]\exp(-\tau^2/\tau_c^2)$. The normalized autocovariance decreases to $e^{-1}$ at $\tau=\tau_c$, so this separation defines the coherence time in the simulation model. We set $\tau_c=\tau_a$ for the turbulence log-gain $Y$ and $\tau_c=\tau_p$ for the beam displacement components $X_1,X_2$. These choices give the target derivative standard deviations $\sigma_{\dot Y}=\sqrt{2}\sigma_Y/\tau_a$ and $\eta=\sqrt{2}\sigma/\tau_p$.
Unless stated otherwise, $\sigma_Y^2=0.1$, $A_0=1$, $\sigma=1$ in normalized displacement units, and $w_{\mathrm{eq}}=2\gamma\sigma$. Thresholds are $10\log_{10}(h_0/A_0)$ in decibels.

To separate the comparisons from an application-specific time scale, we express all channel-evolution times in units of a reference time $t_{\rm ref}>0$. LCRs are reported in dimensionless form by multiplying each rate by $t_{\rm ref}$. For fixed gain distributions and fixed normalized temporal parameters, changing $t_{\rm ref}$ rescales physical LCRs inversely and fade durations proportionally, leaving the normalized results and relative errors unchanged. Assigning $t_{\rm ref}$ a physical value requires calibration of the temporal model to the link of interest.

For each fixed channel-parameter configuration, the threshold sweeps use 20 independently generated time series of the composite gain $H(t)$. These series share the same statistical parameters but use independent realizations of $Y(t)$, $X_1(t)$, and $X_2(t)$. Each series contains $1.5\times10^6$ samples at $\Delta t=0.05 \times t_{\rm ref}$, representing approximately $75{,}000 \times t_{\rm ref}$ of simulated channel evolution. The same 20 series are used at every threshold in each sweep.

The slow-pointing configuration for the QP-LCR comparison uses $\tau_a=t_{\rm ref}$ and $\tau_p=100 \times t_{\rm ref}$, whereas the slow-turbulence configuration for the QT-LCR comparison uses $\tau_a=100 \times t_{\rm ref}$ and $\tau_p=t_{\rm ref}$. The equal-time configuration uses $\tau_a=\tau_p=t_{\rm ref}$. At each threshold, LCR is estimated by dividing the total downcrossing count over the 20 series by their combined observation time. In stationarity, this downcrossing rate equals the upcrossing rate in \eqref{eq:rice}. At low thresholds, crossings are rare, so random variations in their count can produce large relative changes in the estimated LCR. Markers are therefore displayed only when the total count across the 20 series is at least 20. This cutoff is a display criterion.

The slow-pointing and slow-turbulence comparisons use the QP-LCR and QT-LCR, respectively, while both gains continue to vary in the simulations with the finite coherence times specified above. The QP-LCR neglects the time derivative due to pointing, and the QT-LCR neglects that due to turbulence; both retain the marginal distributions of the two gains. These comparisons therefore test how accurately each limiting LCR approximates the crossing rate when the slower gain still varies.

The slow-pointing comparison uses the closed-form QP-LCR obtained from \eqref{eq:lcr_case1} and \eqref{eq:B_def}. For the slow-turbulence comparison, the QT-LCR is given by the closed form \eqref{eq:lcr_qt_closed_form} at zero boresight and is evaluated using the integral \eqref{eq:lcr_case2_radial} at nonzero boresight. For equal coherence times, the unified integral gives the exact LCR $L_H$, accounting for the time variation of both gains.

\begin{figure}[!t]
\centering
\includegraphics[width=0.9518\columnwidth]{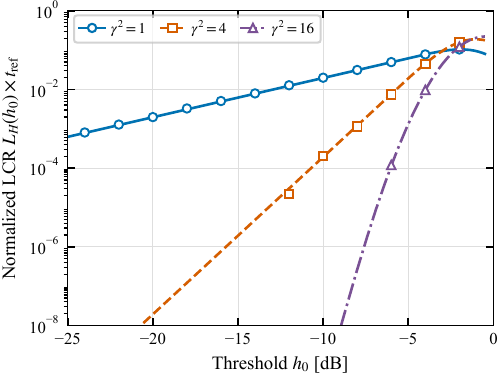}
\caption{Normalized composite-channel LCR with slowly varying pointing for $\gamma^2\in\{1,4,16\}$, $\sigma_Y^2=0.1$, and $s=0$. Lines show $L_H^{(\mathrm{QP})}$ from \eqref{eq:lcr_case1}. Simulation markers use finite coherence times $\tau_a=t_{\rm ref}$ and $\tau_p=100 \times t_{\rm ref}$.}
\label{fig:lcr1}
\end{figure}

Fig.~\ref{fig:lcr1} compares the closed form for
$L_H^{(\mathrm{QP})}$ with simulations of slowly varying
pointing. The simulation markers lie close to the closed-form
curves. At low thresholds, these curves decrease more steeply
as $\gamma^2$ increases. To explain this behavior, we take the
QP limit first at zero boresight and then let $h_0\to0$ with
the remaining channel parameters fixed. This gives
$\Phi(d_h)\to1$, so \eqref{eq:lcr_case1} and \eqref{eq:B_def}
yield
\begin{equation*}
L_H^{(\mathrm{QP})}(h_0)
\sim C\left(\frac{h_0}{A_0}\right)^{\gamma^2},
\qquad h_0\to0,
\end{equation*}
where $C>0$ is independent of $h_0$. For a fixed required
received power and unchanged channel statistics, increasing
the transmit power by 10~dB lowers $h_0$ by a factor of ten.
The link can then tolerate 10~dB more fading loss before
entering outage. In the low-threshold QP regime, the power
law predicts that the rate at which outages begin decreases
asymptotically by a factor of $10^{\gamma^2}$.
Although turbulence drives the
crossings, the pointing-loss distribution sets the exponent
$\gamma^2$. Its statistics must therefore be retained when
predicting the benefit of additional power margin, even when
pointing motion can be neglected.

\begin{figure}[!t]
\centering
\includegraphics[width=0.9518\columnwidth]{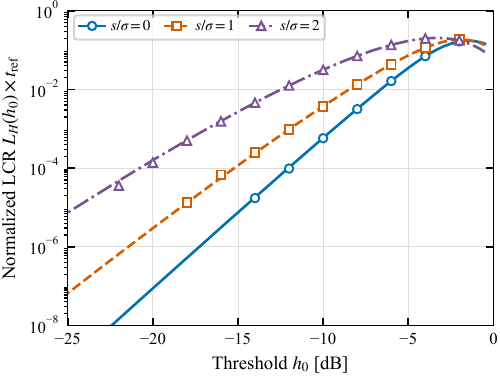}
\caption{Normalized composite-channel LCR with slowly varying turbulence for $\gamma^2=4$, $\sigma_Y^2=0.1$, and $s/\sigma\in\{0,1,2\}$. Lines show $L_H^{(\mathrm{QT})}$, given by the closed form \eqref{eq:lcr_qt_closed_form} for $s=0$ and the integral \eqref{eq:lcr_case2_radial} for $s\ne0$. Simulation markers use finite coherence times $\tau_p=t_{\rm ref}$ and $\tau_a=100 \times t_{\rm ref}$.}
\label{fig:lcr2}
\end{figure}

Fig.~\ref{fig:lcr2} compares $L_H^{(\mathrm{QT})}$ with
simulations of slowly varying turbulence for different
boresight offsets. For the offsets considered, the LCR
increases with the offset at the plotted deep thresholds.
Larger offsets shift the beam-position distribution outward,
increasing the radial probability density near the large
displacements at which these crossings occur. This raises
the crossing rate while the pointing jitter amplitude and
time scale remain unchanged.

This trend need not extend to higher thresholds. For a fixed
turbulence gain that permits threshold crossings, the radial
crossing boundary moves closer to the receiver center as the
threshold rises. With a large offset, the channel may then
remain below the threshold for much of the time and cross
it less often. Thus, a larger offset need not always produce
a higher LCR, and a lower LCR alone does not imply a smaller
outage probability.

\begin{figure}[!t]
\centering
\includegraphics[width=0.9508\columnwidth]{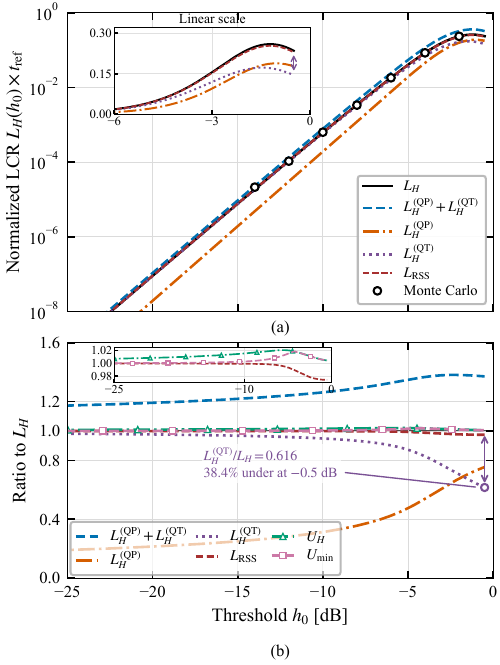}
\setlength{\abovecaptionskip}{2pt}
\caption{Equal coherence times for $\tau_a=\tau_p=t_{\rm ref}$, $\gamma^2=4$, $\sigma_Y^2=0.1$, and $s=0$. Panel (a) compares the exact LCR $L_H$ in \eqref{eq:unified}, the QP-LCR and QT-LCR, their sum upper bound, $L_{\mathrm{RSS}}$, and simulation markers from $-14$ to $-2$~dB, with all rates multiplied by $t_{\rm ref}$. The inset in panel (a) compares the exact, limiting, and RSS LCRs on a linear scale at higher thresholds. Panel (b) shows both limiting LCRs, their sum upper bound, $L_{\mathrm{RSS}}$, $U_H$, and $U_{\min}$, each divided by $L_H$. The inset in panel (b) enlarges the $L_{\mathrm{RSS}}/L_H$, $U_H/L_H$, and $U_{\min}/L_H$ ratios near one.}
\label{fig:unified}
\end{figure}

Fig.~\ref{fig:unified}(a) compares the exact LCR $L_H$, the limiting LCRs $L_H^{(\mathrm{QP})}$ and $L_H^{(\mathrm{QT})}$, and the RSS approximation $L_{\mathrm{RSS}}$ with simulation at equal coherence times. The exact LCR accounts for time variations in both gains and follows the simulated trend. At deep thresholds in this example, the displacement distribution conditioned on $H=h_0$ gives greater weight to large radii, where the pointing contribution to the log-gain derivative is stronger relative to turbulence. The QT-LCR is therefore close to the exact LCR even though the two coherence times are equal. As the threshold rises, neglecting turbulence dynamics becomes less accurate, and the relative QT-LCR error reaches 38.4\% at $-0.5$~dB. The inset in Fig.~\ref{fig:unified}(a) compares the exact, limiting, and RSS LCRs on a linear scale at higher thresholds.

Fig.~\ref{fig:unified}(b) compares $L_H^{(\mathrm{QP})}$, $L_H^{(\mathrm{QT})}$, $L_{\mathrm{RSS}}$, and the upper bounds, all normalized by $L_H$. The weighted-sum upper bound $U_H$ is much closer to the exact LCR than the sum upper bound. The inset in Fig.~\ref{fig:unified}(b) magnifies the ratios near one, showing how the combined upper bound $U_{\min}$ in \eqref{eq:combined_upper} further narrows the certified interval at deeper thresholds. Here and below, $\mathbb E_h[R^2]$ in $U_J$ is evaluated by radial integration under $P_h$ in \eqref{eq:threshold_measure}.

\subsection{Approximation Accuracy}
\label{sec:approximation_accuracy}
\begin{figure}[!t]
\centering
\includegraphics[width=0.9774\columnwidth]{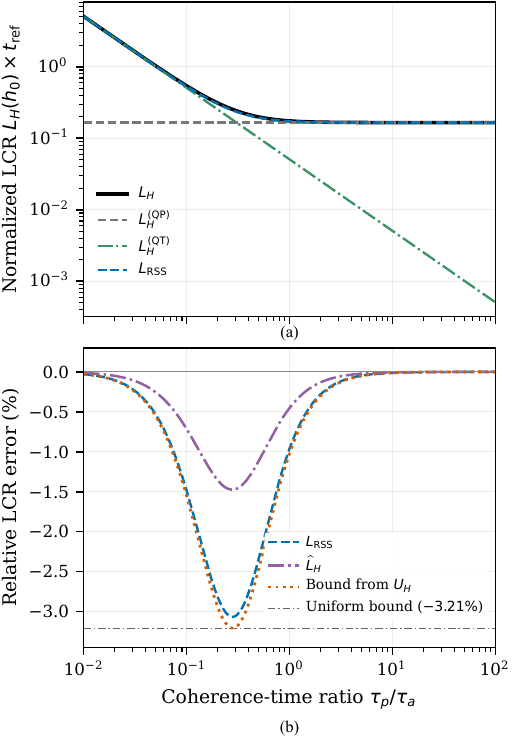}
\setlength{\abovecaptionskip}{2pt}
\caption{Approximation behavior as $\tau_p/\tau_a$ varies for $\gamma^2=8$, $\sigma_Y^2=0.3$, $s=0$, $\tau_a=t_{\rm ref}$, and $10\log_{10}(h_0/A_0)=-3$~dB. Panel (a) shows $L_H$, $L_H^{(\mathrm{QP})}$, $L_H^{(\mathrm{QT})}$, and $L_{\mathrm{RSS}}$, each multiplied by $t_{\rm ref}$. Panel (b) shows the signed relative errors $100(L_{\rm estimate}/L_H-1)$ of $L_{\mathrm{RSS}}$ and $\widehat L_H$, together with the RSS error lower bound $-100(1-L_{\mathrm{RSS}}/U_H)$ and the uniform $-3.21\%$ limit.}
\label{fig:ratio}
\end{figure}

We use converged numerical integration of \eqref{eq:unified} to obtain the reference LCR for evaluating approximation errors. In Fig.~\ref{fig:ratio}, we vary $\tau_p/\tau_a$ while fixing $\tau_a=t_{\rm ref}$, $\gamma^2=8$, $\sigma_Y^2=0.3$, $s=0$, and the normalized threshold at $-3$~dB. Fig.~\ref{fig:ratio}(a) shows the transition from rapid pointing motion relative to turbulence at small ratios to rapid turbulence relative to pointing at large ratios. The largest relative RSS underestimation in this sweep occurs at an intermediate coherence-time ratio below one, where the two limiting LCRs are comparable. The limiting-rate ratio $\rho$ also depends on the gain distributions and reception threshold, so equal coherence times need not give comparable limiting LCRs.

Fig.~\ref{fig:ratio}(b) shows the signed relative error $100\times(L_{\mathrm{RSS}}/L_H-1)$, which is nonpositive because $L_{\mathrm{RSS}}$ underestimates $L_H$. For each channel setting, the signed-error lower bound $-100\times(1-L_{\mathrm{RSS}}/U_H)$ is computed from the two limiting rates without evaluating $L_H$. This bound varies with $\tau_p/\tau_a$, whereas the horizontal $-3.21\%$ line gives the uniform guarantee across the stated model family. The corrected estimate $\widehat L_H$ has a smaller maximum absolute relative error than RSS in this sweep. The relative errors of $L_{\mathrm{RSS}}$ and $\widehat L_H$, together with the signed-error lower bound $-100(1-L_{\mathrm{RSS}}/U_H)$, approach zero in both quasi-static limits.

We evaluate RSS and its analytical error bounds at three boresight offsets, $s/\sigma\in\{0,1,2\}$. For each offset, we combine $\gamma^2\in\{1,2,4,8,16\}$, $\sigma_Y^2\in\{0.05,0.1,0.2,0.3\}$, $\tau_p/\tau_a\in\{0.1,0.3,1,3,10\}$, and normalized thresholds $\{-30,-21,-12,-3\}$~dB, with $\tau_a=t_{\rm ref}$. These choices give $5\times4\times5\times4=400$ conditions per boresight offset and 1200 conditions in total.

Table~\ref{tab:estimators} reports the absolute relative errors $100\times|L_{\rm estimate}/L_H-1|$ of $L_{\mathrm{RSS}}$ and $\widehat L_H$ within each group of 400 conditions. The maximum, median, and 90th-percentile errors are expressed as percentages, with the numerically integrated unified LCR as the reference. The maximum observed RSS underestimation is 3.054\%, 2.718\%, and 1.838\% for $s/\sigma=0$, 1, and 2, respectively. The corrected estimate reduces the maximum error in each group, but increases the median and 90th-percentile errors. The geometric-mean correction shifts the estimate upward from $L_{\mathrm{RSS}}$, which can increase error where $L_{\mathrm{RSS}}$ is already close to the exact LCR. Thus, its smaller uniform error bound need not improve individual estimates. $L_{\mathrm{RSS}}$ remains a lower bound at every point. For the zero-boresight rows, the closed forms in \eqref{eq:lcr_case1} and \eqref{eq:lcr_qt_closed_form} evaluate both estimates without numerical integration; the nonzero-boresight rows use numerical evaluation of the limiting rates.

\begin{table}[!t]
\caption{Absolute relative LCR errors.}
\label{tab:estimators}
\centering
\renewcommand{\arraystretch}{1.2}
\begin{tabular}{@{}clrrr@{}}
\hline
$s/\sigma$ & Estimate & Maximum & Median & 90th percentile\\
\hline
0 & $L_{\mathrm{RSS}}$ & 3.054 & 0.0134 & 0.963\\
 & $\widehat L_H$ & 1.634 & 0.240 & 1.358\\
\hline
1 & $L_{\mathrm{RSS}}$ & 2.718 & 0.0116 & 0.716\\
 & $\widehat L_H$ & 1.634 & 0.230 & 1.376\\
\hline
2 & $L_{\mathrm{RSS}}$ & 1.838 & 0.0100 & 0.392\\
 & $\widehat L_H$ & 1.634 & 0.213 & 1.385\\
\hline
\end{tabular}
\end{table}

At the grid point with the largest observed RSS underestimation (3.05417\% at $\tau_p/\tau_a=0.3$), the RSS underestimation limit $1-L_{\mathrm{RSS}}/U_H$ is 3.19606\%, compared with 29.28585\% from the sum upper bound. Both RSS underestimation limits are computed from the two limiting rates without evaluating the exact LCR. Fig.~\ref{fig:ratio} fixes the gain-distribution parameters and threshold at this grid point and varies $\tau_p/\tau_a$ to show how the RSS error changes with the relative time scales. Across the grid, replacing $U_H$ by $U_{\min}$ reduces the median RSS underestimation limit from 0.7363\% to 0.0653\%, without changing $L_{\mathrm{RSS}}$.

For the larger limiting LCR used alone, the sufficient criterion in \eqref{eq:dominant_tolerance} certifies a relative error below 1\% at 410 of the 1200 conditions ($\epsilon=0.01$). At these points, the larger limiting LCR has a maximum observed relative error of 0.7823\%. Among the 240 conditions with $\tau_p=\tau_a$, the criterion certifies 21, all with the QT-LCR dominant. The limiting-rate ratio should therefore be evaluated at the reception threshold set by the link power margin.

For a stationary ergodic channel with a finite positive LCR, the average fade duration (AFD) and its estimate obtained from $L_{\mathrm{RSS}}$ are
\begin{equation}
T_H=\frac{P_{\rm out}}{L_H},\qquad
T_{\mathrm{RSS}}=\frac{P_{\rm out}}{L_{\mathrm{RSS}}},
\label{eq:afd_application}
\end{equation}
where $P_{\rm out}=P(H<h_0)$ is the stationary outage probability.

In Fig.~\ref{fig:ratio}, with $\tau_a=t_{\rm ref}$ fixed, increasing $\tau_p/\tau_a$ from $0.1$ to $10$ slows pointing motion but leaves the marginal distributions of the two independent gains, and hence $P_{\rm out}\simeq0.229$, unchanged. The normalized RSS rate $t_{\rm ref}L_{\mathrm{RSS}}$ decreases from $0.534$ to $0.166$, and the corresponding normalized mean fade-duration estimate $T_{\mathrm{RSS}}/t_{\rm ref}$ increases from $0.429$ to $1.38$. The same outage probability therefore accompanies fewer fades with a longer mean duration.

Applying the analytical guarantees to measured links requires validating the channel model and assumptions in Section~\ref{sec:model}.

\section{Conclusion}
\label{sec:conclusion}
For composite FSO channels with independent lognormal turbulence and Rician pointing displacement, the exact conditional crossing-rate representation provides a common basis for the two quasi-static limiting LCRs and the resulting bounds on the exact LCR. Both limiting LCRs retain the marginal distributions of turbulence and pointing, and the RSS lower bound becomes exact in either quasi-static limit. Combining the RSS lower bound with the weighted-sum upper bound guarantees relative RSS underestimation below 3.21\% across positive thresholds, finite boresight offsets, and temporal rates under the stated model and temporal assumptions.

The geometric mean of the two bounds gives a corrected estimate with a uniform two-sided relative-error bound below 1.65\%, although it need not improve accuracy at every operating point. The weighted-sum upper bound also provides a sufficient condition, based on the ratio of the two limiting LCRs at the reception threshold, for using the larger limiting LCR alone within a prescribed tolerance. At zero boresight, closed forms for both limiting LCRs allow RSS and the weighted-sum upper bound to be evaluated without numerical integration. Gaussian-process simulations assessed the analytical expressions under specified temporal conditions, while comparisons with converged numerical integration gave a maximum observed RSS underestimation of approximately 3.05\% across 1200 sampled channel conditions. Applying these results to measured links requires verifying the channel-model assumptions.

\appendices
\section{Proof of the Weighted-Sum Upper Bound}
\label{app:sharp_upper}

We prove Proposition~\ref{prop:sharp_upper} by comparing the average of $\psi(r)=\sqrt{a^2+c^2r^2}$ under the threshold-conditioned distribution $P_h$ with its average under a Rayleigh distribution having the same mean $m_h$. For $a,c>0$, log-concavity and the common mean imply that the radius densities cross at two positive radii. Convexity of $\psi$ then orders the two averages. Multiplying by $M_h$ in \eqref{eq:threshold_rate_moments} yields the LCR upper bound. We finally show that this bound can be approached with any fixed positive ratio of the two limiting LCRs.

\subsection{Conditional Density and Log-Concavity}
Working with squared radii simplifies the comparison because the square of a Rayleigh radius has an exponential distribution. Under $P_h$, set $\mathcal V=R^2$ and denote its density by $f_{\mathcal V,h}$. In \eqref{eq:threshold_measure}, the change of variables $u=r^2$ gives $r\,dr=du/2$ and absorbs the factor $r$ in the Rician density \eqref{eq:rician}. Combining the remaining factors with the Gaussian threshold weight gives
\begin{equation}
f_{\mathcal V,h}(u)\propto
e^{-A u^2-Bu}I_0(k_s\sqrt u),\qquad u\ge0,
\label{eq:conditional_squared_radius}
\end{equation}
where
\begin{align}
A=\frac{2}{\sigma_Y^2w_{\mathrm{eq}}^4}>0,\,\,
B=\frac{1}{2\sigma^2}
+\frac{2(T-\mu_Y)}{\sigma_Y^2w_{\mathrm{eq}}^2},\,\,
k_s=\frac{s}{\sigma^2}.
\label{eq:conditional_radius_parameters}
\end{align}
The sign of $B$ is unrestricted. Since $-Au^2-Bu$ is strictly concave for $A>0$, it remains to show that $\ln I_0(k_s\sqrt u)$ is concave in $u$. The standard $J_0$ product and the relation $I_0(z)=J_0(iz)$~\cite[Eqs.~10.21.15 and 10.27.6]{dlmf_bessel} give
\begin{equation}
I_0(k_s\sqrt u)=\prod_{n=1}^\infty
\left(1+\frac{k_s^2u}{j_{0,n}^2}\right),
\label{eq:bessel_log_concavity}
\end{equation}
where $j_{0,n}$ is the $n$th positive zero of $J_0$. Each finite partial product has a logarithm that is concave in $u$. These concave logarithms converge pointwise to $\ln I_0(k_s\sqrt u)$, which is finite and therefore also concave. Adding the strictly concave term $-Au^2-Bu$ therefore gives a strictly concave log-density in \eqref{eq:conditional_squared_radius}, including for $s>0$.

\subsection{Two Crossings of the Radius Densities}
We now compare the conditional radius density with a Rayleigh density having the same mean. Let $p_h(r)=2r f_{\mathcal V,h}(r^2)$ be the density of $R$ under $P_h$. The comparison Rayleigh variable $R_*=m_hS$ introduced in the proof of Proposition~\ref{prop:sharp_upper} has density
\begin{equation}
p_*(r)=2\lambda_h r e^{-\lambda_h r^2},\qquad
\lambda_h=\frac{\pi}{4m_h^2},
\label{eq:rayleigh_comparison}
\end{equation}
for $r\ge0$. Then $\mathbb E[R_*]=\sqrt\pi/(2\sqrt{\lambda_h})=m_h$. The common factor $2r$ cancels in the density ratio. For $u>0$, define
\begin{equation}
J(u)=\ln\frac{p_h(\sqrt u)}{p_*(\sqrt u)}
=\ln f_{\mathcal V,h}(u)+\lambda_h u-\ln\lambda_h,
\label{eq:radius_density_ratio}
\end{equation}
with $J(0)$ defined by continuity. Adding the affine term $\lambda_h u-\ln\lambda_h$ preserves the strict concavity of $\ln f_{\mathcal V,h}(u)$, so $J(u)$ is strictly concave. Moreover, since $I_0(x)\le e^x$ for $x\ge0$ from its integral representation~\cite[Eq.~10.32.1]{dlmf_bessel}, the quadratic term $-Au^2$ in $\ln f_{\mathcal V,h}(u)$ dominates at large $u$ and gives $J(u)\to-\infty$ as $u\to\infty$. If $J(u)$ were nonpositive for all $u\ge0$, then $p_h(r)\le p_*(r)$ for all $r\ge0$ with strict inequality in the tail, which would contradict that both densities integrate to one. Thus $J(u)$ takes positive values somewhere, and strict concavity together with the negative tail ensures that the set where $J(u)>0$ is a nonempty bounded interval.

Equality of the means ensures that this positive interval starts strictly above zero. Write $\Delta(r)=p_h(r)-p_*(r)$, which has the same sign as $J(r^2)$ for $r>0$. Normalization and the common mean give
\begin{equation}
\int_0^\infty\Delta(r)\,dr=0,\qquad
\int_0^\infty r\Delta(r)\,dr=0.
\label{eq:radius_equal_moments}
\end{equation}
If $J(0)\ge0$, strict concavity of $J(u)$ and the nonempty bounded positive interval would make $J(r^2)$ and $\Delta(r)$ positive for $0<r<r_2$ and negative for $r>r_2$, with a single positive crossing at $r_2$. Then $(r-r_2)\Delta(r)$ would be strictly negative for all $r>0$ with $r\ne r_2$, contradicting that its integral vanishes by \eqref{eq:radius_equal_moments}. Thus $J(0)<0$, so $J(r^2)$ and $\Delta(r)$ have two positive crossings $0<r_1<r_2$. Consequently, the density difference $\Delta(r)$ is positive for $r_1<r<r_2$ and negative for $0<r<r_1$ and $r>r_2$.

\subsection{Convex Comparison and the LCR Upper Bound}
The equal-moment, two-crossing comparison is a classical convex-order criterion~\cite[Sec.~1, Lemma~b]{karlin1963}. To apply it directly here, choose the secant line $\ell(r)=\alpha+\beta r$ through $(r_1,\psi(r_1))$ and $(r_2,\psi(r_2))$. Normalization and the common mean in \eqref{eq:radius_equal_moments} give $\int_0^\infty\ell(r)\Delta(r)\,dr=0$, so subtracting the line leaves the difference of the averages unchanged. Because $\psi(r)=\sqrt{a^2+c^2r^2}$ is convex in $r$, it lies below this line between the crossings and above it outside. The sign pattern of $\Delta$ therefore gives $[\psi(r)-\ell(r)]\Delta(r)\le0$, and hence
\begin{equation}
\mathbb E_h[\psi(R)]-\mathbb E[\psi(R_*)]
=\int_0^\infty\![\psi(r)-\ell(r)]\Delta(r)\,dr\le0.
\label{eq:rayleigh_convex_order}
\end{equation}
The integrals are finite because $\psi(r)\le a+cr$ and both radii have finite first moments. If $a=0$ or $c=0$, $\psi$ is linear or constant, and the same mean gives equality directly.

Since $R_*^2$ has an exponential distribution with rate $\lambda_h$, integration by parts for $c>0$ gives
\begin{align}
\mathbb E[\psi(R_*)]
&=\int_0^\infty\sqrt{a^2+c^2u}\,
\lambda_h e^{-\lambda_h u}\,du\nonumber\\
&=a+\frac{c^2}{2}\int_0^\infty
\frac{e^{-\lambda_hu}}{\sqrt{a^2+c^2u}}\,du\nonumber\\
&=a+\frac{c\sqrt\pi}{2\sqrt{\lambda_h}}
\operatorname{erfcx}\!\left(\frac{a\sqrt{\lambda_h}}{c}\right).
\label{eq:rayleigh_norm_mean}
\end{align}
Substituting $t=(\sqrt{\lambda_h}/c)\sqrt{a^2+c^2u}$ in the integral left after integration by parts yields a Gaussian tail starting at $a\sqrt{\lambda_h}/c$ with exponential prefactor $e^{\lambda_h a^2/c^2}$, giving the $\operatorname{erfcx}$ term. Using $\sqrt\pi/(2\sqrt{\lambda_h})=m_h$ from \eqref{eq:rayleigh_comparison} and multiplying by $M_h$ then gives \eqref{eq:sharp_upper_def}.

\subsection{Sharpness of the Upper Bound}
It remains to show that the exact LCR can approach the upper bound while the two limiting LCRs retain a prescribed positive ratio. We construct channel settings for which the threshold-conditioned radial distribution $P_h$ and the mean-matched Rayleigh distribution used in $U_H$ converge to the same Rayleigh distribution. Set $s=0$, so that the marginal radius is Rayleigh with scale $\sigma$. Hold $\sigma$, $\sigma_Y^2$, $T$, and $a>0$ fixed, and let $g=\gamma^2\to\infty$. Since $w_{\mathrm{eq}}^2=4g\sigma^2$, the threshold weight $f_Y(T+r^2/(2g\sigma^2))$ converges to the positive constant $f_Y(T)$. Boundedness of $f_Y$ and the finite Rayleigh first moment justify dominated convergence in the normalizing and first-moment integrals. The normalizing integral of this weight against $f_R$ tends to $f_Y(T)>0$, so the radius under $P_h$ converges in distribution to a Rayleigh radius with scale $\sigma$. Writing $m_h^{(g)}$ for the conditional mean to indicate its dependence on $g$, we obtain $m_h^{(g)}\to\sigma\sqrt{\pi/2}$. Here, $P_h$, $\mathbb E_h$, $M_h$, and $\lambda_h$ also depend on $g$, although this dependence is suppressed in the notation.

To keep the limiting-rate ratio fixed, we adjust $\eta_g$, which does not affect the marginal distributions or $m_h^{(g)}$. Writing $c_g=4\eta_g/w_{\mathrm{eq}}^2=\eta_g/(g\sigma^2)$, \eqref{eq:threshold_rate_moments} gives $L_H^{(\mathrm{QP})}/L_H^{(\mathrm{QT})}=a/(c_gm_h^{(g)})$. For a prescribed $\rho>0$, choose $\eta_g=ag\sigma^2/(\rho m_h^{(g)})$ so that $c_gm_h^{(g)}=a/\rho$ and $L_H^{(\mathrm{QP})}/L_H^{(\mathrm{QT})}=\rho$ for every $g$. Define $\psi_g(r)=\sqrt{a^2+c_g^2r^2}$. Because $\sqrt{\pi}/(2\sqrt{\lambda_h})=m_h^{(g)}$ in \eqref{eq:rayleigh_comparison}, fixing $c_gm_h^{(g)}=a/\rho$ keeps the average of $\psi_g$ under the comparison Rayleigh distribution in \eqref{eq:rayleigh_norm_mean} constant across $g$,
\begin{equation*}
\frac{U_H}{M_h}=a+\frac{a}{\rho}
\operatorname{erfcx}\!\left(\frac{\sqrt\pi\rho}{2}\right).
\end{equation*}
Meanwhile, $m_h^{(g)}\to\sigma\sqrt{\pi/2}$ implies $c_g\to a/(\rho\sigma\sqrt{\pi/2})$, so $\psi_g(r)$ converges pointwise and satisfies $\psi_g(r)\le a+Cr$ for all sufficiently large $g$, with $C$ independent of $g$. Writing the conditional expectation in terms of the fixed Rayleigh density $f_R$ gives
\begin{equation*}
\mathbb E_h[\psi_g(R)]
=\frac{\displaystyle\int_0^\infty
\psi_g(r)f_Y\!\left(T+\frac{r^2}{2g\sigma^2}\right)f_R(r)\,dr}
{\displaystyle\int_0^\infty
f_Y\!\left(T+\frac{r^2}{2g\sigma^2}\right)f_R(r)\,dr}.
\end{equation*}
The numerator integrand is bounded by the integrable function $K(a+Cr)f_R(r)$, where $K=\sup_y f_Y(y)<\infty$ is independent of $g$. The denominator has the positive limit $f_Y(T)$ established above. By dominated convergence, $L_H/M_h=\mathbb E_h[\psi_g(R)]$ converges to the average of the limiting function under the limiting Rayleigh distribution with scale $\sigma$ and mean $\sigma\sqrt{\pi/2}$. Since the limiting coefficient times this mean is again $a/\rho$, the limiting average equals the constant $U_H/M_h$ displayed above. Cancelling $M_h$ yields $L_H/U_H\to1$, and the ratio $L_H/L_{\mathrm{RSS}}$ approaches the expression maximized in \eqref{eq:rss_global_constant} at the prescribed $\rho$.

\section{Unique Global Maximum of the Error Factor}
\label{app:rss_constant}

We show that the upper-bound ratio $U_H/L_{\mathrm{RSS}}$ has a unique global maximum, which determines the constant $C_*$ in Proposition~\ref{prop:rss_certificate}. This ratio depends only on $\rho=L_H^{(\mathrm{QP})}/L_H^{(\mathrm{QT})}$ when $L_H^{(\mathrm{QT})}>0$. Let $p=\pi/2$ and write the function in \eqref{eq:rss_global_constant} as
\begin{equation}
E(\rho)=\operatorname{erfcx}(\sqrt\pi\rho/2),\qquad
F(\rho)=\frac{\rho+E(\rho)}{\sqrt{1+\rho^2}}.
\end{equation}
Using \eqref{eq:erfcx_def} gives $E'(\rho)=p\rho E(\rho)-1$, so differentiation yields
\begin{align}
F'(\rho)&=\frac{\rho G(\rho)}{(1+\rho^2)^{3/2}},\nonumber\\
G(\rho)&=\mathcal D(\rho)E(\rho)-\rho,\qquad
\mathcal D(\rho)=p\rho^2+p-1.
\label{eq:error_factor_derivative}
\end{align}
For $\rho>0$, the factor multiplying $G(\rho)$ is positive. The sign of $G(\rho)$ therefore determines where $F(\rho)$ increases or decreases.

To determine these sign changes, we rescale $G$ so that the special function $E$ disappears on differentiation. Since $\mathcal D(\rho)\ge p-1>0$, the function $W(\rho)=G(\rho)e^{-p\rho^2/2}/\mathcal D(\rho)$ has the same sign and zeros as $G(\rho)$. In the equivalent form $W(\rho)=e^{-p\rho^2/2}[E(\rho)-\rho/\mathcal D(\rho)]$, the identity for $E'$ gives
\begin{equation*}
\frac{d}{d\rho}\left[e^{-p\rho^2/2}E(\rho)\right]
=e^{-p\rho^2/2}\left[E'(\rho)-p\rho E(\rho)\right]
=-e^{-p\rho^2/2}.
\end{equation*}
Differentiating $-e^{-p\rho^2/2}\rho/\mathcal D(\rho)$ and adding the derivative above gives
\begin{equation}
W'(\rho)=
\frac{p[(2-p)\rho^2-(p-1)]}{\mathcal D(\rho)^2}
e^{-p\rho^2/2}.
\label{eq:error_factor_unique_maximum}
\end{equation}

Because $1<p<2$, \eqref{eq:error_factor_unique_maximum} shows that $W$ strictly decreases on $[0,\rho_c]$ and strictly increases on $[\rho_c,\infty)$, where $\rho_c=\sqrt{(p-1)/(2-p)}$. 

Since $0<E(\rho)\le1$ and $\rho/\mathcal D(\rho)\to0$ as $\rho\to\infty$, the factor $E(\rho)-\rho/\mathcal D(\rho)$ remains bounded while $e^{-p\rho^2/2}\to0$, giving $\lim_{\rho\to\infty}W(\rho)=0$. Because $W$ strictly increases toward zero on $[\rho_c,\infty)$, it is negative for all $\rho\ge\rho_c$, and in particular $W(\rho_c)<0$. Together with $W(0)=1$, continuity and strict decrease on $[0,\rho_c]$ imply that $W$ crosses zero at a unique point $\rho_*\in(0,\rho_c)$. Consequently, $W(\rho)$ is positive on $[0,\rho_*)$ and negative for all $\rho>\rho_*$.

Since $F'(\rho)$ has the same sign as $G(\rho)$ and $W(\rho)$ for $\rho>0$, $F$ strictly increases before $\rho_*$ and strictly decreases after it. Together with $F(0)=\lim_{\rho\to\infty}F(\rho)=1$, this proves analytically that $\rho_*$ is the unique global maximizer.

We then compute $\rho_*$ and $C_*=F(\rho_*)$ numerically by solving $G(\rho_*)=0$, which gives $\rho_*\simeq0.917$ and $C_*\simeq1.033$, and evaluate the error bound in \eqref{eq:rss_error_guarantee} from the unrounded value of $C_*$. Choosing $\rho=\rho_*$ in the parameter sequence of Appendix~\ref{app:sharp_upper} yields $L_H/L_{\mathrm{RSS}}\to C_*$, which establishes the sharpness of the uniform RSS error bound in Proposition~\ref{prop:rss_certificate} as a supremum over the stated model family.

\end{document}